\documentclass{article}

\usepackage{graphicx}
\usepackage{indentfirst,csquotes}
\usepackage{amssymb,amsthm,amsmath}
\usepackage{xcolor,paralist,titlesec,fancyhdr,etoolbox}
\usepackage{algorithm}
\usepackage{algpseudocode}
\usepackage{lipsum}
\usepackage{authblk}
\usepackage[round,authoryear]{natbib}
\usepackage{booktabs}        
\usepackage{threeparttable}  
\usepackage{enumitem}        

\newtheorem{theorem}{Theorem}

\newtheorem{assumption}[theorem]{Assumption}

\newtheorem{corollary}[theorem]{Corollary}

\theoremstyle{remark}
\newtheorem{remark}{Remark}

\providecommand{\bbeta}{\boldsymbol{\beta}}
\providecommand{\bx}{\mathbf{x}}
\providecommand{\bv}{\mathbf{v}}
\providecommand{\bg}{\mathbf{g}}
\providecommand{\bh}{\mathbf{h}}
\providecommand{\bH}{\mathbf{H}}
\providecommand{\bJ}{\mathbf{J}}
\providecommand{\cA}{\mathcal{A}}
\providecommand{\cC}{\mathcal{C}}
\providecommand{\cD}{\mathcal{D}}
\providecommand{\cE}{\mathcal{E}}
\providecommand{\cG}{\mathcal{G}}
\providecommand{\cI}{\mathcal{I}}

\providecommand{\cR}{\mathcal{R}}
\providecommand{\cU}{\mathcal{U}}
\providecommand{\cW}{\mathcal{W}}
\providecommand{\RE}{\widetilde{\mathrm{RE}}}
\providecommand{\REBIC}{\mathrm{REBIC}}
\providecommand{\supp}{\operatorname{supp}}
\providecommand{\argmin}{\operatorname*{arg\,min}}

\titleformat{\section}{\normalfont\Large\bfseries\centering}{\thesection.}{0.5em}{}
\titlespacing*{\section}{0pt}{2.5ex}{1.5ex}

\usepackage{hyperref}
\hypersetup{colorlinks=true, linkcolor=black, citecolor=black, filecolor=black, urlcolor=black}
\usepackage{orcidlink}      

\title{InCox: Incremental Lasso Cox regression for batched and streaming high-dimensional survival data}

\author[1,2,3]{Yunwei Zhang\,\orcidlink{0000-0003-2173-3185}\textsuperscript{$\dagger$,$\ast$}}
\author[4,5]{Siyuan Wu\,\orcidlink{0000-0003-2871-5473}\textsuperscript{$\dagger$}}

\affil[1]{School of Mathematics, Statistics, Chemistry and Physics, Murdoch University, 90 South Street, Murdoch, WA 6150, Australia}
\affil[2]{School of Mathematical and Physical Sciences, Macquarie University, 4--6 Eastern Road, Sydney, NSW 2109, Australia}
\affil[3]{School of Mathematics and Statistics, The University of Sydney, Corner of Parramatta and City Roads, Sydney, NSW 2006, Australia}
\affil[4]{Computational Biomedicine Lab, College of Science and Engineering, James Cook University, 1 James Cook Drive, Townsville, QLD 4811, Australia}
\affil[5]{Centre for Tropical Bioinformatics and Molecular Biology, Australian Institute of Tropical Health and Medicine, James Cook University, 11 Charles Street, Cairns, QLD 4870, Australia}

\date{\small $^\dagger$ These authors contributed equally. \quad $^\ast$ Corresponding author.}

\begin{document}
\maketitle

\begin{abstract}
The Cox proportional hazards model is widely used to relate covariates to time-to-event outcomes. In many applications, survival data arrive in batches, from different registries or at different times, and earlier records may no longer be accessible when a new batch arrives. We propose InCox, an Incremental Lasso Cox model for high-dimensional right-censored survival data. It updates its estimates using each new batch and a compact summary of earlier batches. We show that InCox has the same error bound as the Lasso fitted to all data with a separate baseline hazard for each batch, and that this bound shrinks as events accumulate.
In simulations with low- and high-dimensional data and with small and large batches, InCox provides variable selection, effect estimates and prediction close to those of the Lasso fit, and delaying the update protects the estimates when strong effects meet batches with few events. We further illustrate InCox on breast cancer data from five cohorts: after every cohort, InCox selects the same variables as this fit to all cohorts received so far, while keeping the patient-level data of only the two most recent cohorts. We also provide an R package that implements InCox.
\end{abstract} 


\bigskip

\section{Introduction}
The Cox proportional hazards model \citep{Cox1972} provides a fundamental framework for relating covariates to censored time-to-event outcomes. It has been widely used in medical and health research to estimate treatment effects, identify prognostic factors and develop clinical risk-prediction models \citep{Deo2021,McLernon2023}. Contemporary survival analyses, however, increasingly involve multiple cohorts maintained by different studies, institutions, or clinical data repositories. New cohorts or patient records may also become available sequentially over calendar time. Although refitting the model to all patient-level data at each analysis time may be statistically desirable, this approach is often impractical. Centralising patient-level records across cohorts may be restricted by data-governance and privacy requirements, while the size and complexity of modern clinical and genomic data may make data transfer and analysis computationally inefficient. Retrieving, storing, and combining all historical records whenever a new cohort becomes available can therefore impose substantial data-management and computational burdens.

A growing literature has considered the incremental analysis of survival data when observations or cohorts become available sequentially. Early work by \citet{Xue2020} developed an online procedure for monitoring the proportional hazards assumption as batches of survival data accumulate. \citet{Wu2021} proposed an online updating framework for estimating regression parameters and the baseline hazard function, using a piecewise-constant approximation of the baseline hazard to enable inference without accessing historical patient-level observations. More recently, methods have been developed for specific challenges arising in sequential multi-cohort analyses. \citet{Ding2024} introduced a penalisation- and similarity-based procedure for renewable risk assessment across heterogeneous time-to-event cohorts, while \citet{Li2025} proposed a renewable model-averaging approach for survival prediction. \citet{Choi2025} developed online Bayesian inference for Cox regression with low-dimensional tabular data. Related developments include online inference for censored quantile regression \citep{Deng2026} and a bandit-based approach to online survival analysis under the Cox proportional hazards model \citep{Xu2026}. Despite these developments, existing methods generally target model checking, low-dimensional inference, prediction, or cohort heterogeneity. Methods for incrementally fitting a high-dimensional penalised Cox model across separately maintained cohorts, without accessing patient-level data from previously analysed cohorts, remain limited, particularly when each newly available cohort or data batch contains only a small number of observations.

For high-dimensional survival data, penalised Cox regression provides a direct approach to estimating the regression coefficients while performing variable selection. The Lasso penalty was first incorporated into the Cox model by \citet{Tibshirani1997}, and efficient coordinate-descent algorithms were subsequently developed to compute the complete regularisation path \citep{Simon2011}. These methods provide interpretable estimates of covariate effects and enable patient-level risk prediction, but they are designed for static settings in which all observations are jointly available. Extending this approach to sequentially available cohorts is computationally challenging because the Cox partial likelihood has no closed-form maximiser and its risk sets may include patients from multiple cohorts. The challenge is further intensified in high-dimensional settings, where the large parameter space makes second-order optimisation methods, such as the Newton--Raphson algorithm, computationally demanding.

Gradient-based optimisation offers a potential way to overcome these difficulties by updating the regression coefficients directly without computing or inverting a high-dimensional Hessian matrix. Among gradient-based methods, stochastic gradient descent (SGD) has been applied to Cox regression for large-scale survival data. \citet{Kvamme2019} proposed CoxCC, which approximates the full risk set by sampling controls for each observed event. \citet{Tarkhan2022} subsequently developed BigSurvSGD, a mini-batch SGD algorithm designed to improve the representation of the full risk sets within individual batches. More recently, \citet{Xu2025} proposed CoxBR, a chain-based batch-recombination method that further refines SGD-based estimation for the Cox model. However, these methods primarily estimate the regression coefficients from a static dataset that remains accessible throughout model fitting. They do not directly address high-dimensional penalised estimation across separately maintained cohorts when previously analysed patient-level data cannot be revisited, particularly when each newly available cohort is small.

Motivated by the data of the Molecular Taxonomy of Breast Cancer International Consortium (METABRIC) \citep{curtis2012genomic, pereira2016somatic}, which comprise five patient cohorts with clinical and high-dimensional genomic measurements, we propose InCox, an incremental Lasso Cox model for both low- and high-dimensional survival data. This data represents a setting in which clinical and genomic data are maintained across separate cohorts and patient-level records from previously analysed cohorts may not be revisited when an additional cohort becomes available. InCox processes each cohort as one batch. At every update, it fits the Lasso to a summary of earlier batches and to the batches that are still held as patient-level data, providing selected markers and their estimated effects related to survival. 

Our contributions address both real-world challenges and methodological advances in statistics. To tackle feature selection when historical data are no longer accessible, InCox fits a high-dimensional penalised Cox model across separately maintained cohorts without revisiting patient-level data once they have been discarded, even when each new cohort or batch contains few observations. Methodologically, InCox is built on three key ideas. First, each batch is treated as a stratum, so that no risk set spans batches and each cohort may have its own baseline hazard. Second, before the records of a batch are discarded, its negative log partial likelihood is replaced by its second-order Taylor expansion, a quadratic summary whose size does not depend on the number of patients. This follows renewable estimation \citep{luo2020renewable}, but our summary retains the gradient term of the expansion, which matters under a Lasso penalty \citep{gao2026renewable} and while recent batches are still held. In the unpenalised, low-dimensional setting, the same summary is used by \citet{Xue2020} and in Remark~1 of \citet{Ding2024}. Third, a batch enters the summary only once the batches that arrived after it contain at least $H$ events, so that its expansion is taken at a better estimate. This delay matters when batches contain few events and effects are strong, and our theory shows that it converts a condition on the first batch into a condition on the events received before the first batch is summarised.

We introduce the proposed InCox model in Section~\ref{sec:method}. The simulation study is described in Section~\ref{sec:simulation} and its results are reported in Section~\ref{sec:results}. We apply InCox to the METABRIC data in Section~\ref{sec:application}. Finally, we discuss the method in Section~\ref{sec:discussion} and conclude in Section~\ref{sec:conclusion}.

\section{Methodology}\label{sec:method}

\begin{figure}[t]
\centering
\includegraphics[width=\textwidth]{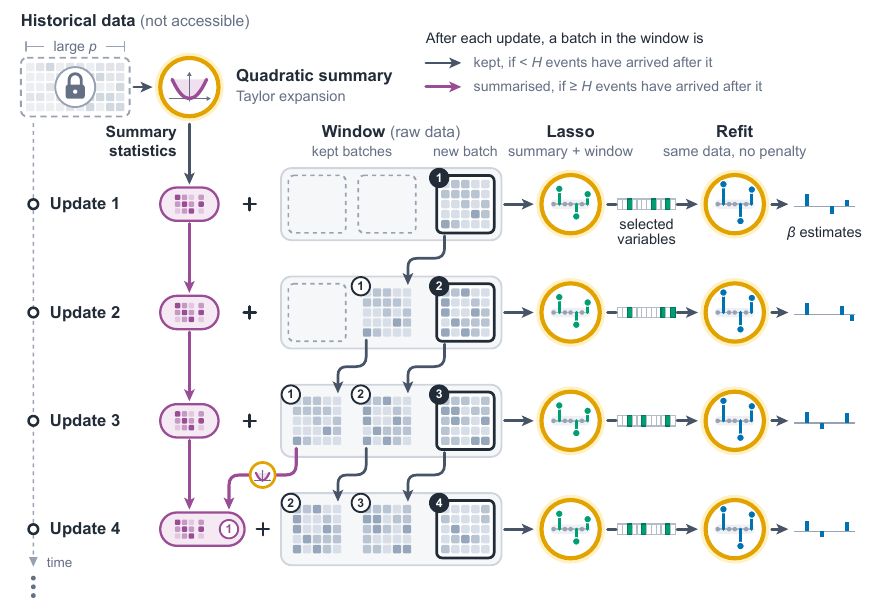}
\caption{Schematic of the InCox model. Each row represents one update when a new batch arrives. We use 4 updates in this illustration. Within each update, a summary statistic is required as an input together with the new batch data, and a Lasso Cox model is fitted to select variables. A refit on the selected variables then gives the coefficient estimates.
The window, which contains the new batch and the batches kept from earlier updates, represents delayed updates. After each update, a batch stays in the window if fewer than $H$ events have arrived after it (grey arrows). Once at least $H$ events have arrived after it (in this example, batch 1 after update 3), the batch is added to the summary statistics by a second-order Taylor expansion (quadratic summary, purple arrow) and its patient-level records are discarded. Here, batch 1 waits for two new batches because batch 2 alone carries fewer than $H$ events, and batches 2 and 3 together carry no less than $H$ events. Batch 1 therefore appears in the summary statistics of update 4 (circled 1). Historical data enter the summary statistics in the same way and are not accessible. With $H = 0$ (InCox-NW), no delayed updates are performed.}\label{fig:schematic}

\end{figure}

We now describe InCox, which performs variable selection and effect estimation at the same time for high-dimensional streaming time-to-event data. Figure~\ref{fig:schematic} gives an overview, using an example of four updates. Section~\ref{sec:model} sets out the model and the stratified objective, and Section~\ref{sec:renewable} defines the quadratic summary. Section~\ref{sec:delayed} gives the rule for absorbing batches and the error bounds, and Sections~\ref{sec:tuning} and~\ref{sec:algorithm} give the choice of the penalty and the algorithm.

\subsection{Model, notation and the stratified objective}\label{sec:model}

We introduce the following notation and use it throughout. The data arrive as a stream of batches. Batch $j = 1, 2, \dots$ is $\cD_j = \{(Y_i, \delta_i, \bx_i) : i \in \cI_j\}$, where $Y_i > 0$ is the observed (possibly censored) time of subject $i$, $\delta_i \in \{0, 1\}$ its event indicator and $\bx_i \in \mathbb{R}^p$ its vector of time-fixed covariates. Batch $j$ has $n_j = |\cI_j|$ subjects and $d_j = \sum_{i \in \cI_j} \delta_i$ events, and after the arrival of batch $b$ we write $N_b = \sum_{j \le b} n_j$ and $E_b = \sum_{j \le b} d_j$. Subject $i$ of batch $j$ has the hazard
\begin{equation}\label{eq:model}
\lambda_{0j}(t) \exp(\bx_i^\top \bbeta_0), \qquad i \in \cI_j,
\end{equation}
with an unspecified baseline hazard $\lambda_{0j}$ for each batch and log hazard ratios $\bbeta_0$ common to all batches. Batches are formed and ordered before their outcomes are seen (Assumptions~\ref{as:model} and \ref{as:batches} below), and the outcomes of a batch are final when it arrives.


With Breslow's treatment of ties \citep{breslow1974}, the negative log partial likelihood of batch $j$ is
\begin{equation}\label{eq:batchnll}
\ell_j(\bbeta) = \sum_{i \in \cI_j} \delta_i \Big\{ -\bx_i^\top \bbeta + \log \sum_{k \in \cR_j(Y_i)} \exp(\bx_k^\top \bbeta) \Big\},
\qquad \cR_j(t) = \{k \in \cI_j : Y_k \ge t\},
\end{equation}
so that every risk set contains members of batch $j$ only. With $S_{0j}(t; \bbeta) = \sum_{k \in \cR_j(t)} \exp(\bx_k^\top \bbeta)$ and $S_{1j}(t; \bbeta) = \sum_{k \in \cR_j(t)} \bx_k \exp(\bx_k^\top \bbeta)$, the gradient of \eqref{eq:batchnll} is
\begin{equation}\label{eq:batchgrad}
\bg_j(\bbeta) = -\sum_{i \in \cI_j} \delta_i \Big\{ \bx_i - \frac{S_{1j}(Y_i; \bbeta)}{S_{0j}(Y_i; \bbeta)} \Big\}.
\end{equation}
Both $\bg_j$ and the Hessian $\bH_j$ are sums over the events of batch $j$. We call an event of batch $j$ informative if its risk set within the batch contains at least two subjects. Let $d_j^+$ be the number of informative events of batch $j$, with tied events counted separately, and $D_b^+ = \sum_{j \le b} d_j^+$. An event that is not informative contributes nothing to $\ell_j$ and can only occur at the last observed time of its batch, so a batch has at most one.

The target of InCox is the Lasso \citep{Tibshirani1997} for the stratified loss $L_b = \sum_{j \le b} \ell_j$ of all data received by arrival $b$, scaled as $F_b = L_b / N_b$,
\begin{equation}\label{eq:offline}
\hat\bbeta_b(\lambda) \in \argmin_{\bbeta \in \mathbb{R}^p} \big\{ F_b(\bbeta) + \lambda \|\bbeta\|_1 \big\},
\end{equation}
which we call the offline stratified fit, Offline-S. Dividing $L_b$ by the number of events instead of $N_b$ would change only the scale of $\lambda$. For comparison we also use the offline pooled fit, Offline-P, the Lasso for the partial likelihood of all data in a single stratum. Its risk sets $\{k \in \cI_1 \cup \dots \cup \cI_b : Y_k \ge t\}$ compare subjects across batches, and it assumes one baseline hazard for all batches.

Risk sets stay within batches because pooled risk sets would compare an event with earlier subjects whose records have been discarded. The baseline hazards $\lambda_{0j}$ do not enter \eqref{eq:batchnll}, and adding a fixed vector to every covariate vector of batch $j$ leaves $\ell_j$, $\bg_j$ and $\bH_j$ unchanged. The target \eqref{eq:offline}, the stored summary of Section~\ref{sec:renewable} and the InCox estimate are therefore unaffected by batch-specific baseline hazards and by covariate shifts that are constant within a batch. This is a known property of stratification, which \citet{bayle2025} also note for their distributed estimator. Remarks~\ref{rem:onepass} and~\ref{rem:price} make the choice of risk sets precise and give its price.

\begin{remark}[One-pass risk sets]\label{rem:onepass}
One-pass processing forces stratification within the class of partial likelihoods for sampled risk sets of \citet{borgan1995}, in which each case is compared with one sampled set of subjects weighted by design weights and the baseline hazard is left unspecified. Suppose that the set of each case is drawn when the case's batch is processed, from that batch and from any stored records of earlier batches. Then every subject of another batch receives design weight zero, so each term compares the case only with members of its own batch (Supplementary Material). Sequential risk sets, which compare an event of batch $b$ with all subjects of batches $1, \dots, b$ still at risk, are not of this kind: used without design weights, their score at $\bbeta_0$ lacks in general the centring given the batch partition and the covariates that Theorem~\ref{thm:error} needs (Supplementary Material).
\end{remark}

\begin{remark}[The price of stratification]\label{rem:price}
The information lost by confining risk sets to a batch has a closed form at $\bbeta_0 = \mathbf{0}$ without censoring. A batch of $n_j \ge 2$ subjects then has $E\{\bH_j(\mathbf{0})\} = (n_j - \mathcal{H}_{n_j}) \Sigma$, where $\mathcal{H}_n = \sum_{k \le n} 1/k$ and $\Sigma$ is the covariance matrix of the covariates (Supplementary Material). Each subject therefore carries the factor $1 - \mathcal{H}_{n_j}/n_j$ of $\Sigma$, the classical factor of \citet{savage1954}, which equals $0.25$, $0.54$ and $0.82$ at $n_j = 2$, $5$ and $20$ and tends to $1$, the factor of a single large stratum. The shortfall from $1$ is the price of allowing batch-specific baseline hazards.
\end{remark}

\subsection{The renewable quadratic summary}\label{sec:renewable}

Before discarding a batch, InCox replaces its loss by the second-order Taylor polynomial at an expansion point $\bar\bbeta$,
\begin{equation}\label{eq:taylor}
q_j(\bbeta; \bar\bbeta) = \ell_j(\bar\bbeta) + \bg_j(\bar\bbeta)^\top (\bbeta - \bar\bbeta) + \tfrac12 (\bbeta - \bar\bbeta)^\top \bH_j(\bar\bbeta) (\bbeta - \bar\bbeta),
\end{equation}
which keeps the gradient term. Quadratic summaries without the gradient term are used in the renewable estimation of \citet{luo2020renewable}. The streaming estimators of \citet{gao2026renewable}, \citet{liu2026online} and \citet{ham2026online} and the integrative estimator of \citet{cai2022shir} also keep the gradient term.

Batch $j$ is absorbed, that is, replaced by $q_j(\cdot\,; \bar\bbeta_j)$, after the fit at its absorption time $a(j) \ge j$, or never if $a(j) = \infty$. The absorbed batches after arrival $b$ are $\cA_b = \{j : a(j) \le b\}$, those absorbed at arrival $b$ are $\cU_b = \{j : a(j) = b\}$, and the raw window at arrival $b$ is $\cW_b = \{1, \dots, b\} \setminus \cA_{b-1}$. The absorbed quadratics sum to $\frac12 \bbeta^\top \bJ_b \bbeta - \bh_b^\top \bbeta + c_b$, with
\begin{equation}\label{eq:state}
\begin{aligned}
\bJ_b &= \sum_{j \in \cA_b} \bH_j(\bar\bbeta_j), \\
\bh_b &= \sum_{j \in \cA_b} \big\{ \bH_j(\bar\bbeta_j) \bar\bbeta_j - \bg_j(\bar\bbeta_j) \big\}, \\
c_b &= \sum_{j \in \cA_b} \big\{ \ell_j(\bar\bbeta_j) - \bg_j(\bar\bbeta_j)^\top \bar\bbeta_j + \tfrac12 \bar\bbeta_j^\top \bH_j(\bar\bbeta_j) \bar\bbeta_j \big\},
\end{aligned}
\end{equation}
and InCox stores this state together with the counts $N_b$ and $E_b$. At arrival $b$ the surrogate of the stratified loss is
\begin{equation}\label{eq:surrogate}
Q_b(\bbeta) = \sum_{j \in \cW_b} \ell_j(\bbeta) + \tfrac12 \bbeta^\top \bJ_{b-1} \bbeta - \bh_{b-1}^\top \bbeta + c_{b-1}, \qquad \Phi_b = Q_b / N_b,
\end{equation}
in which each window batch is its own stratum. With $\mathbb{R}^p_M = \{\bbeta \in \mathbb{R}^p : \supp \bbeta \subseteq M\}$ for $M \subseteq \{1, \dots, p\}$, the Lasso fit and the refit on $M$ are
\begin{equation}\label{eq:fits}
\tilde\bbeta_b(\lambda) \in \argmin_{\bbeta \in \mathbb{R}^p} \big\{ \Phi_b(\bbeta) + \lambda \|\bbeta\|_1 \big\}, \qquad
\check\bbeta_b(M) \in \argmin_{\bbeta \in \mathbb{R}^p_M} Q_b(\bbeta).
\end{equation}
InCox reports the refit $\bbeta_b^{\mathrm{rep}} = \check\bbeta_b(\hat M_b)$ on the support $\hat M_b$ selected by the rule of Section~\ref{sec:tuning}, which also avoids the shrinkage of the Lasso fit. Every batch of $\cU_b$ is absorbed at $\bar\bbeta_j = \bbeta_b^{\mathrm{rep}}$, and its records are discarded. Figure~\ref{fig:schematic} shows four updates.

The absorption history enters the InCox estimate only through Taylor remainders. For any absorption history and any expansion points,
\begin{equation}\label{eq:remainder}
Q_b = L_b - \sum_{j \in \cA_{b-1}} \bar r_j, \qquad \bar r_j = \ell_j - q_j(\cdot\,; \bar\bbeta_j),
\end{equation}
and each remainder $\bar r_j$ vanishes at $\bar\bbeta_j$ together with its gradient and its Hessian (Supplementary Material). Absorbing a batch at the current estimate therefore leaves the value, the gradient and the Hessian of the surrogate at that point unchanged, so the reported refit remains a minimiser after the absorption step. This is why InCox absorbs at the estimate it reports. The surrogate is convex and bounded below, so the Lasso fit and the offline stratified fit exist for every $\lambda > 0$, whereas the refit need not exist. In low dimension and without a penalty, the same state with risk sets confined to blocks is the cumulatively updated estimating equation that \citet{Xue2020} apply to the Cox score, following \citet{schifano2016online}.

The gradient term matters because of the penalty. Without a penalty, the gradient of the surrogate vanishes at its minimiser, and a quadratic centred there without a linear term is the same summary up to a constant. Under an $\ell_1$ penalty, the Karush--Kuhn--Tucker conditions give $\nabla Q_b\{\tilde\bbeta_b(\lambda)\} = -N_b \lambda \boldsymbol{\xi}_b$, with a subgradient $\boldsymbol{\xi}_b$ of the $\ell_1$ norm whose coordinates are $\pm 1$ on the support of the fit, so a summary that drops the gradient term no longer matches the earlier batches to first order \citep[display~(5) and Remark~1]{gao2026renewable}. In particular, it discards the evidence in the score for covariates that are not selected at the time of absorption.

\subsection{Delayed update and event threshold}\label{sec:delayed}

Events carry the information in a Cox update because the curvature of a batch is bounded by a multiple of its number of informative events. An absorbed batch thus adds to the error bound of InCox at most a multiple of its informative events times the squared $\ell_1$ error of its expansion point, an error that shrinks as informative events accumulate (Theorem~\ref{thm:error} and Corollary~\ref{cor:delayed} below). Therefore, a quadratic built from few events at a poor expansion point may misrepresent its batch along the Lasso path.

The estimate is updated at every batch. What InCox delays is the absorption of a batch into the summary: a batch stays in the window as patient-level data until the batches that arrived after it carry at least $H$ events. We call $H$ the event threshold. After reporting $\bbeta_b^{\mathrm{rep}}$, InCox sets $V = \cW_b$ and, while $V$ is nonempty and
\begin{equation}\label{eq:window}
\sum_{j \in V \setminus \{\min V\}} d_j \ge H,
\end{equation}
absorbs the oldest batch $\min V$ at $\bbeta_b^{\mathrm{rep}}$ and removes it from $V$. With $H = 0$ every batch is absorbed after its own fit, $a(j) = j$, which gives the plain renewable update; we call it InCox-NW (no window). With $H = \infty$ no batch is absorbed, and InCox coincides with Offline-S. We use InCox with $H = 80$ as the default value (InCox-W). The target \eqref{eq:offline} is the same for every $H$ by construction, and absorbing at a later estimate resembles the re-expansions of \citet{schifano2016online} and \citet{jordan2019communication}.

\subsubsection*{Error bounds}

We now state when InCox is as accurate as Offline-S and what the delayed update changes. Throughout, $C$ denotes a positive numerical constant whose value may change between appearances. The Supplementary Material gives the proofs.

Let $\bbeta_0$ have support $S$ with $s = |S| \ge 1$, and let $\cC = \{\bv \in \mathbb{R}^p : \|\bv_{S^c}\|_1 \le 3 \|\bv_S\|_1\}$. Curvature is measured per informative event through the cumulative stratified Hessian $\tilde\bH_b = (D_b^+)^{-1} \sum_{j \le b} \bH_j(\bbeta_0)$, by its compatibility constant $\tilde\kappa_b$, its restricted eigenvalue $\RE_b$ and, for an integer $m \ge s$, its $m$-sparse eigenvalue $\tilde\mu_b(m)$,
\begin{equation*}
\tilde\kappa_b^2 = \inf_{\mathbf{0} \ne \bv \in \cC} \frac{s\, \bv^\top \tilde\bH_b \bv}{\|\bv_S\|_1^2}, \qquad
\RE_b^2 = \inf_{\mathbf{0} \ne \bv \in \cC} \frac{\bv^\top \tilde\bH_b \bv}{\|\bv\|_2^2}, \qquad
\tilde\mu_b(m) = \inf_{\bv \ne \mathbf{0},\, |\supp \bv| \le m} \frac{\bv^\top \tilde\bH_b \bv}{\|\bv\|_2^2},
\end{equation*}
all set to $0$ when $D_b^+ = 0$. The covariate range of batch $j$ is $K_j = \max_{i, i' \in \cI_j} \|\bx_i - \bx_{i'}\|_\infty$, and $\bar K_b = \max_{j \le b} K_j$. The results use the penalties
\begin{equation}\label{eq:penalty}
\lambda_b = \frac{c_\lambda \bar K_b \{D_b^+ \iota_b\}^{1/2}}{N_b}, \qquad \iota_b = \log \frac{2p N_b b(b+1)}{\epsilon},
\end{equation}
with the realised $D_b^+$ and $\bar K_b$, a level $\epsilon \in (0, 1)$ and a numerical constant $c_\lambda$. Finally, $A = D_{a(1)}^+$ is the number of informative events seen when batch~1 is absorbed, and the screening event at arrival $b$ is $\cE_{\mathrm{ref}, b} = \{S \subseteq \hat M_b, |\hat M_b| \le m\}$.

\begin{assumption}[Stratified Cox model]\label{as:model}
Let $\cG_0$ be the $\sigma$-field generated by the batch partition and all covariate vectors. The batches are nonempty and every observed time satisfies $0 < Y_i < \infty$. There are a vector $\bbeta_0$, common to all batches, and nonrandom, finite, continuous and nondecreasing functions $\Lambda_{0j}$ with $\Lambda_{0j}(0) = 0$ such that, for every batch $j$ and $i \in \cI_j$, the process $N_i(t) = 1\{Y_i \le t, \delta_i = 1\}$ has the compensator $\int_0^t 1\{Y_i \ge u\} \exp(\bx_i^\top \bbeta_0)\, d\Lambda_{0j}(u)$ with respect to the filtration generated by $\cG_0$ and the outcome history of batch $j$, and no two subjects of a batch have an event at the same time.
\end{assumption}

\begin{assumption}[Batches formed without their outcomes]\label{as:batches}
Conditionally on $\cG_0$, the outcomes of different batches are independent.
\end{assumption}

\begin{assumption}[Curvature of the cumulative stratified information]\label{as:curvature}
For a horizon $B$ and constants $\tilde\kappa_*, \widetilde{\mathrm{RE}}_* > 0$ and $\epsilon' \in [0, 1)$, the event that $\tilde\kappa_t \ge \tilde\kappa_*$ and $\RE_t \ge \widetilde{\mathrm{RE}}_*$ at every arrival $t \le B$ with $D_t^+ > \Theta_1(B) = C s^2 \bar K_B^4 \iota_B / \tilde\kappa_*^4$ has probability at least $1 - \epsilon'$. Where the refit is used, the event that $\tilde\mu_t(m) \ge \tilde\mu_*$ at every arrival $t \le B$ with $D_t^+ > \Theta_3(B) = C m^2 \bar K_B^4 \iota_B / \tilde\mu_*^2$ also has probability at least $1 - \epsilon'$, for a constant $\tilde\mu_* > 0$.
\end{assumption}

In words, Assumption~\ref{as:model} is the Cox model of \citet[Section~2]{huang2013oracle} applied batch by batch, with a baseline hazard of its own for each batch and coefficients common to all; censoring may depend on the covariates and differ between batches. Assumption~\ref{as:batches} holds for independent observations that arrive in fixed batches, also when batches differ in baseline hazard, censoring and covariate distribution. Because $\cG_0$ contains the batch partition, the two assumptions exclude, in general, closing a batch once a set number of deaths has been recorded or forming a batch from the outcomes of earlier batches. Assumption~\ref{as:curvature} is a compatibility and restricted-eigenvalue condition of the kind used by \citet{huang2013oracle}, placed on the cumulative stratified information per informative event and only at arrivals that have already seen many informative events, so no batch needs curvature on its own unless it alone carries that many.

\begin{theorem}[Error bounds in terms of informative events]\label{thm:error}
Let Assumptions~\ref{as:model} to \ref{as:curvature} hold, let the penalties follow \eqref{eq:penalty}, and let the absorption history satisfy $a(j) \ge j$ and $a(1) \le a(j)$ for every $j$, as the window rule \eqref{eq:window} does for every $H$. There is an event of probability at least $1 - \epsilon - \epsilon'$ on which (a) and (b) hold if $a(1) \ge B$ or
\begin{equation}\label{eq:Acondition}
A \ge \Theta_2(B) = C \frac{s^4 \bar K_B^8 \iota_B}{\tilde\kappa_*^8}.
\end{equation}
\begin{enumerate}
\item[(a)] At every arrival $b \le B$ with $D_b^+ > \Theta_1(B)$, every InCox fit $\tilde\bbeta_b = \tilde\bbeta_b(\lambda_b)$ and every offline stratified fit $\hat\bbeta_b = \hat\bbeta_b(\lambda_b)$ satisfy, for $\bbeta^\circ \in \{\tilde\bbeta_b, \hat\bbeta_b\}$,
\begin{equation*}
\|\bbeta^\circ - \bbeta_0\|_1 \le C \frac{s \bar K_b}{\tilde\kappa_*^2} \Big( \frac{\iota_b}{D_b^+} \Big)^{1/2}, \qquad
\|\bbeta^\circ - \bbeta_0\|_2 \le C \frac{s^{1/2} \bar K_b}{\tilde\kappa_* \widetilde{\mathrm{RE}}_*} \Big( \frac{\iota_b}{D_b^+} \Big)^{1/2},
\end{equation*}
and $(\bbeta^\circ - \bbeta_0)^\top \tilde\bH_b (\bbeta^\circ - \bbeta_0) \le C (s \bar K_b^2 / \tilde\kappa_*^2)(\iota_b / D_b^+)$.
\item[(b)] At such an arrival, $\boldsymbol{\Delta}_b = \tilde\bbeta_b - \hat\bbeta_b$ satisfies $\boldsymbol{\Delta}_b^\top \tilde\bH_b \boldsymbol{\Delta}_b = 0$ if $b \le a(1)$, and otherwise
\begin{equation*}
\boldsymbol{\Delta}_b^\top \tilde\bH_b \boldsymbol{\Delta}_b \le C \psi_b \frac{s \bar K_b^2}{\tilde\kappa_*^2} \cdot \frac{\iota_b}{D_b^+}, \qquad
\psi_b = \frac{s \bar K_b^2}{\tilde\kappa_*^2} \Big( \frac{\iota_b}{D_b^+} \Big)^{1/2} \Big\{ 1 + \frac{s \bar K_b^2}{\tilde\kappa_*^2} \Big( 1 + \log \frac{D_b^+}{A} \Big) \Big\} \le C.
\end{equation*}
\item[(c)] There is an event of probability at least $1 - \epsilon - \epsilon'$ on which the following holds if $\cE_{\mathrm{ref}, t}$ holds at every absorption time $t \le B - 1$ and, when $a(1) \le B - 1$, $A \ge C m^4 \bar K_B^8 \iota_B / \tilde\mu_*^4$. At every arrival $b \le B$ with $D_b^+ > \Theta_3(B)$ at which $\cE_{\mathrm{ref}, b}$ holds, the reported refit $\check\bbeta_b$ is unique and $\|\check\bbeta_b - \bbeta_0\|_1 \le C m \bar K_b \tilde\mu_*^{-1} (\iota_b / D_b^+)^{1/2}$.
\end{enumerate}
\end{theorem}

Parts (a) and (b) are proved for a variant of InCox that reports and absorbs the Lasso fit $\tilde\bbeta_b(\lambda_b)$ instead of the refit. For InCox as defined above, they hold at the arrivals $b \le B$ with $D_b^+ > \max\{\Theta_1(B), \Theta_3(B)\}$ under the conditions of part (c), with another factor $\psi_b \le C$ and probability at least $1 - \epsilon - 2\epsilon'$ (Supplementary Material). Both parts rest on a deterministic bound that holds at every realisation, for every absorption history, arbitrary expansion points and any penalty that satisfies its conditions. It asks for curvature only of the cumulative stratified Hessian at $\bbeta_0$ and places no condition on the Hessian of a single batch. Its main tool is a comparison of Hessians within a stratum, which moves the curvature of every absorbed quadratic to $\bbeta_0$ and takes the place of the bounded third derivative used for other models by \citet{gao2026renewable}. The probability statement rests on a bound for the score that runs the batches one after another on a single time axis; it extends Lemma~3.3(ii) of \citet{huang2013oracle} to batch strata with batch-specific baseline hazards, conditionally on the batch partition and the covariates.

The absorption history enters Theorem~\ref{thm:error} only through $A$, the number of informative events seen when batch~1 is absorbed. Corollary~\ref{cor:delayed} gives $A$ under the window rule.

\begin{corollary}[Delayed update]\label{cor:delayed}
Let the absorption history be produced by the window rule \eqref{eq:window} with an event threshold $H \in [0, \infty)$, and suppose that batch~1 is absorbed. Then every batch $j$ has $a(j) \ge j$, the map $a(\cdot)$ is nondecreasing, $a(1) = \min\{b \ge 1 : \sum_{j=2}^b d_j \ge H\}$ and
\begin{equation*}
A \ge D_1^+ + H - \{a(1) - 1\},
\end{equation*}
and $A \ge D_1^+ + H/2$ if every batch $j \in \{2, \dots, a(1)\}$ that has an event has at least two. If $H = 0$, then $a(j) = j$ for every $j$ and $A = D_1^+$. Hence condition \eqref{eq:Acondition} of Theorem~\ref{thm:error} holds when $D_1^+ + H - \{a(1) - 1\} \ge \Theta_2(B)$, and for InCox-NW it is a condition on the first batch alone.
\end{corollary}

\begin{remark}[Interpretation]\label{rem:interpretation}
Theorem~\ref{thm:error} has three consequences. First, InCox has the error bound of Offline-S, and this bound shrinks with the number of informative events, not with the number of subjects; subjects enter only through the logarithmic factor $\iota_b$, the curvature per informative event and the covariate ranges. Second, in the norm of $\tilde\bH_b$ the distance between the two fits is at most $C \psi_b^{1/2}$ times the bound on their errors. When $s$, $\bar K_b$ and $\tilde\kappa_*$ stay fixed, $\psi_b$ tends to zero along arrivals with $\iota_b \{1 + \log(D_b^+/A)\}^2 / D_b^+ \to 0$, so the distance is then of smaller order than the error. Third, the absorption history enters only through $A$, and Corollary~\ref{cor:delayed} shows that the delayed update turns the condition on the first batch of InCox-NW into a condition on the informative events received by the first absorption. The threshold raises $A$ by at least $H - \{a(1) - 1\}$ informative events, which can be zero when the batches that follow the first carry no informative events.
\end{remark}

\begin{remark}[Scope]\label{rem:scope}
The results give sufficient conditions; we do not claim that the condition on the first batch is necessary or that InCox-NW fails without it. The constants are far from sharp: as soon as the curvature bound holds at some arrival, $\Theta_1(B)$ exceeds a million informative events, so the conditions are not met at the sample sizes of applications, and the results show which quantities matter rather than how many events suffice. The theory does not say whether holding later batches in the window helps after the first absorption. Penalties chosen by the rule of Section~\ref{sec:tuning} are not covered, and the refit is covered only on screening events whose probability is not bounded. Outside the events of the theorem, for instance when an early fit misses part of $S$ or an expansion point lies far from $\bbeta_0$, the theory gives no guarantee. Finally, Theorem~1 of \citet{gao2026renewable} needs every batch to hold at least of the order of $s \log p$ observations, whereas our condition concerns $A$, and neither condition implies the other.
\end{remark}

\subsection{Tuning parameter selection}\label{sec:tuning}

The penalty is chosen at every arrival from the raw window and the stored summary alone, on the grid $\lambda_{b,k} = a_k (\log p / N_b)^{1/2}$ with $a_k = 0.08 \times 15^{(k-1)/11}$, $k = 1, \dots, 15$, equally spaced on the log scale from $0.08$ to $2.51$. The Lasso path starts at the largest penalty, uses warm starts, and stops after the first fit with more than $E_b/2$ nonzero coefficients, which is discarded. The remaining supports are scored by R-EBIC, an extended Bayesian information criterion with refit \citep{chen2008extended},
\begin{equation}\label{eq:rebic}
\REBIC_b(M) = 2 Q_b\{\check\bbeta_b(M)\} + |M| \log \tilde E_b + 2 \gamma_b \log \binom{p}{|M|},
\end{equation}
with $\tilde E_b = \max(E_b, 2)$ and $\gamma_b = \max\{0, 1 - \log \tilde E_b / (2 \log p)\}$, the boundary value of the condition of \citet{chen2008extended}. As in \citet{volinsky2000bic} and \citet{wang2021divide}, the number of events replaces the sample size. The minimiser of \eqref{eq:rebic} is selected as $\hat M_b$, and ties go to the smallest penalty. A candidate whose refit does not converge is excluded, since the refit need not exist; if no candidate remains, InCox reports the fit at the largest penalty of the grid, the first fit on the path. R-EBIC is a working rule, which we do not claim to be selection consistent, and the theory of Section~\ref{sec:delayed} does not cover its penalties (Remark~\ref{rem:scope}). We use no zero weight, because a penalised fit need not then exist, and the theory uses unit weights.
\subsection{InCox algorithm}\label{sec:algorithm}

Algorithm~\ref{alg:incox} proceeds as follows. Line~1 starts with an empty summary, $(\bJ, \bh, c) = (\mathbf{0}, \mathbf{0}, 0)$, no subjects or events, an empty raw window and a zero warm start. When batch $b$ arrives (line~3), its records join the raw window $\cW$ as a new stratum, and the counts $N$ and $E$ are increased by its numbers of subjects and events. Line~4 computes the Lasso path of the surrogate $\Phi_b$ from the largest penalty of the grid downwards, starting from the warm start; each fit on the path is computed by a proximal Newton method, which replaces the surrogate by its second-order expansion at the current estimate, solves the resulting penalised quadratic problem by coordinate descent with soft-thresholding updates \citep{Simon2011}, and sets the step by a backtracking line search. Line~5 scores the supports on the path by R-EBIC, reports the refit on the selected support, computed by Newton's method, and keeps the Lasso fit at the selected penalty as the warm start for the next batch. Lines~6 to 9 then absorb the oldest batch of the window at the reported estimate, for as long as the batches after it hold at least $H$ events: its Hessian, gradient and value at $\bbeta_b^{\mathrm{rep}}$ are added to the summary as in \eqref{eq:state}, and its records are discarded. InCox then waits for the next batch and never uses a discarded record again.


\begin{algorithm}[H]
\caption{InCox over a stream of batches}\label{alg:incox}
\begin{algorithmic}[1]
\Require batches $\cD_1, \cD_2, \dots$; event threshold $H \ge 0$; penalty constants $a_1, \dots, a_{15}$
\State $\bJ \gets \mathbf{0}$, $\bh \gets \mathbf{0}$, $c \gets 0$, $N \gets 0$, $E \gets 0$, $\cW \gets \emptyset$, warm start $\bbeta^{w} \gets \mathbf{0}$
\For{$b = 1, 2, \dots$}
  \State receive $\cD_b$; set $N \gets N + n_b$ and $E \gets E + d_b$; add $\cD_b$ to $\cW$ as a new stratum
  \State compute the Lasso path of $\Phi_b$ in \eqref{eq:surrogate} on the grid $\lambda_{b,k} = a_k (\log p / N)^{1/2}$, warm-started at $\bbeta^{w}$
  \State select $\hat M_b$ by R-EBIC \eqref{eq:rebic}, report $\bbeta_b^{\mathrm{rep}} = \check\bbeta_b(\hat M_b)$, and set $\bbeta^{w} \gets \tilde\bbeta_b(\lambda_b)$ at the selected penalty $\lambda_b$
  \While{$\cW \ne \emptyset$ and the strata of $\cW$ other than its oldest, $j_0$, hold at least $H$ events}
    \State $\bJ \gets \bJ + \bH_{j_0}(\bbeta_b^{\mathrm{rep}})$, \ $\bh \gets \bh + \bH_{j_0}(\bbeta_b^{\mathrm{rep}}) \bbeta_b^{\mathrm{rep}} - \bg_{j_0}(\bbeta_b^{\mathrm{rep}})$, and update $c$ as in \eqref{eq:state}
    \State discard the records of $\cD_{j_0}$ and remove $j_0$ from $\cW$
  \EndWhile
\EndFor
\end{algorithmic}
\end{algorithm}

\section{Simulation study}\label{sec:simulation}

\subsection{Simulation settings}\label{sec:sim-settings}

We simulated streams of survival data in which a first batch of $n_1 = 200$ subjects is followed by $B$ batches of $m$ subjects each, so that 1000 subjects are streamed and $N = 1200$ subjects have been received after the last batch. The covariates were Gaussian with unit variances and the autoregressive correlation $\rho^{|k-l|}$ of \citet{Tibshirani1997}, with $\rho = 0.4$. Event times followed the Cox model \eqref{eq:model} with an exponential baseline hazard of $0.5$, common to all batches, and the coefficients $\bbeta_0 = (0.15, 0.30, -0.15, -0.45, -0.75, 0, \dots, 0)^\top$, so that $s = 5$ covariates have an effect. Censoring times were independent and exponential, with a rate calibrated by Monte Carlo to provide censoring proportions $0.3$ or $0.6$. 

We varied the number of covariates, censoring rate and the batch size, leading to a total of 12 settings (Table 1). We designed low-, medium- and high-dimensional survival data by varying the number of covariates $p$ with $20$, $200$ and $2000$. Two batch sizes $10$ and $200$ were considered. With $p = 20$ the first batch already holds more events than covariates, so every update is low-dimensional; with $p = 200$ no single batch holds as many events as covariates, but the accumulated data do, so the fit crosses from the high-dimensional to the low-dimensional regime during the streaming; and with $p = 2000$ the covariates outnumber the subjects of the whole stream. Together with the two censoring proportions $0.3$ and $0.6$, this gives about 7, 4, 140 and 80 events per streamed batch. The twelve combinations of $p$, $m$ and the censoring proportion are listed in Table~\ref{tab:sim-settings}. Each setting was replicated 100 times, and the concordance index was computed on an independent test sample of 1000 subjects drawn from the same model.

\begin{table}[!t]
\caption{Main simulation settings.\label{tab:sim-settings}}%
\begin{tabular*}{\columnwidth}{@{\extracolsep\fill}lrrrrrr@{\extracolsep\fill}}
\toprule
Setting & $p$ & $m$ & $B$ & Censoring & Events per batch \\
\midrule
L1 & 20   & 10  & 100 & 0.3 & 7  \\
L2 & 20   & 10  & 100 & 0.6 & 4  \\
L3 & 20   & 200 & 5   & 0.3 & 140 \\
L4 & 20   & 200 & 5   & 0.6 & 80  \\
\midrule
M1 & 200  & 10  & 100 & 0.3 & 7   \\
M2 & 200  & 10  & 100 & 0.6 & 4  \\
M3 & 200  & 200 & 5   & 0.3 & 140 \\
M4 & 200  & 200 & 5   & 0.6 & 80 \\
\midrule
H1 & 2000 & 10  & 100 & 0.3 & 7  \\
H2 & 2000 & 10  & 100 & 0.6 & 4   \\
H3 & 2000 & 200 & 5   & 0.3 & 140  \\
H4 & 2000 & 200 & 5   & 0.6 & 80 \\
\hline
\end{tabular*}
\begin{tablenotes}%
\item $p$, number of covariates; $m$, subjects per streamed batch; $B$, number of streamed batches; Censoring, censoring proportion. Every stream has a first batch of 200 subjects followed by 1000 streamed subjects. L, low-dimensional ($p = 20$); M, crossing from the high- to the low-dimensional regime during the stream ($p = 200$); H, high-dimensional ($p = 2000$).
\end{tablenotes}
\end{table}

The above twelve settings were our main simulation settings. To study the impact of the effect size measured by the scale of $\beta$ coefficients, we also included additional settings having effect size twice, four times, five times and ten times 
the original scale, for all twelve combinations of $p$, batch size and censoring rate. This was motivated by the delayed update design of InCox, where large effects made the risk-set weights $\exp(\bx_k^\top\bbeta_0)$ very unequal, so the partial likelihood would be far from quadratic between sparse models and the truth, and the quadratic summary of an absorbed batch could misrepresent its batch along the Lasso path (Section~\ref{sec:delayed}). We would like to examine such effect and especially InCox's ability with the small batch size of $10$ under such scenario. 

Additionally, the main settings use a baseline hazard common to all batches. To mimic batches that come from different sites or periods, we also generated settings in which every batch $b$ has its own Weibull baseline hazard $\lambda_{0b}(t) = 0.5\, U_b \kappa_b t^{\kappa_b - 1}$, with a level $U_b \sim \mathrm{Gamma}(2, 2)$, of mean $1$ and variance $1/2$, and a shape $\kappa_b = \exp(Z_b)$ with $Z_b \sim N(0, 0.4^2)$, drawn independently for every batch. The event time of subject $i$ of batch $b$ is then $\{\mathcal{E}_i / (0.5\, U_b\, e^{\bx_i^\top\bbeta_0})\}^{1/\kappa_b}$, with $\mathcal{E}_i$ standard exponential. The test sample followed the common baseline hazard ($U_b = \kappa_b = 1$). We ran these settings for all twelve combinations of $p$, batch size and censoring rate and for all effect sizes. 
Because the baseline hazards do not enter the stratified partial likelihood \eqref{eq:batchnll}, InCox and Offline-S remain correctly specified, whereas Offline-P, which assumes one baseline hazard for all batches, does not.

\subsection{Methods benchmark and evaluation}

Five methods were benchmarked with all simulation settings, including the Offline-P, Offline-S, InCox-NW, InCox-W and the Latest-batch-Lasso. The Latest-batch-Lasso method is the naive fit using the latest batch only because the historical data are not accessible. The other four methods are defined in Section~\ref{sec:method}. 

The benchmark focused on three aspects of performances: feature selection, effect estimation, and prediction. For feature selection, we recorded the number of true positives (TP) and false positives (FP), and summarised variable-selection performance using the true positive rate (TPR), false discovery rate (FDR), false positive rate (FPR), and the Matthews Correlation Coefficient (MCC), defined as
\[
\mathrm{TPR}=\frac{\mathrm{TP}}{\mathrm{TP}+\mathrm{FN}},
\qquad
\mathrm{FDR}=\frac{\mathrm{FP}}{\mathrm{TP}+\mathrm{FP}},
\qquad
\mathrm{FPR}=\frac{\mathrm{FP}}{\mathrm{FP}+\mathrm{TN}},
\]

\[
\mathrm{MCC} = \frac{\mathrm{TP} \cdot \mathrm{TN} - \mathrm{FP} \cdot \mathrm{FN}}{\sqrt{(\mathrm{TP} + \mathrm{FP})(\mathrm{TP} + \mathrm{FN})(\mathrm{TN} + \mathrm{FP})(\mathrm{TN} + \mathrm{FN})}}.
\]

For effect estimation, we used the estimation error (EE), $\|\hat\bbeta - \bbeta_0\|_2 = \sqrt{\sum_{k=1}^{p}(\hat\beta_k - \beta_{0k})^2}$, which is the Euclidean distance between the estimated and the true $\beta$ coefficients over all $p$ covariates.
For prediction performance, we used the C-index \citep{Harrell1982}, with higher values indicating better performances.

\section{Simulation results}\label{sec:results}
In this section, we present results from our simulation study about selection of signal variables, coefficient estimates, prediction performance and computational cost. We additionally examine the effect of batch-specific baseline hazards and the sensitivity of the delayed update of InCox. 

\subsection{Coefficient estimation and selection of signal variables}
\begin{figure}[!t]%
\includegraphics[width=1\textwidth]{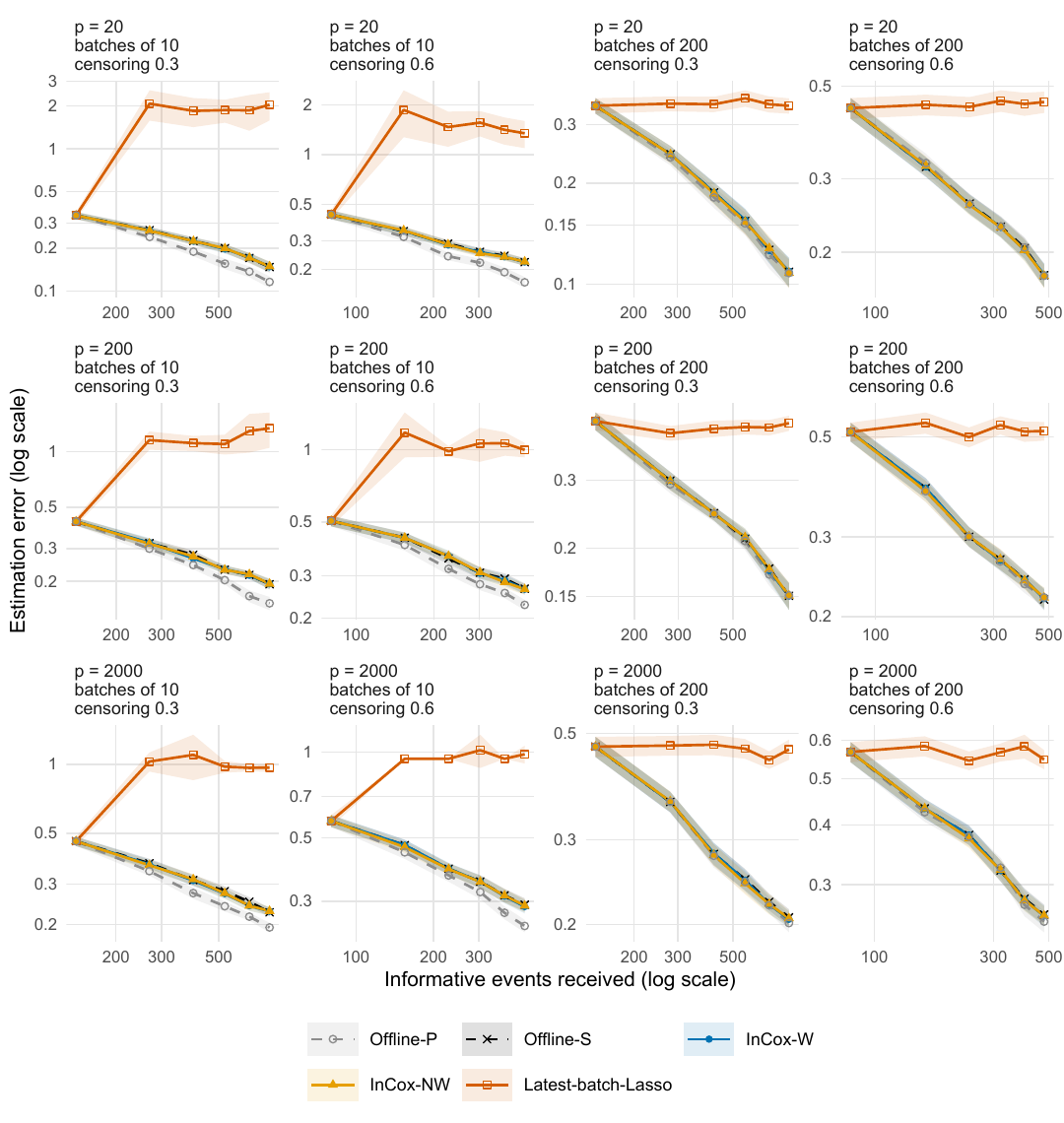}
\caption{Estimation error in the twelve main settings. 
X-axis: the number of informative events received, at $N = 200, 400, \dots, 1200$ subjects. Y-axis: Estimation error (EE) on logarithmic scales. 
Lines are means over 100 replicates and bands are $\pm 2$ Monte Carlo standard errors. 
At $N = 200$ only the first batch has been received and all methods coincide.}\label{fig:error}
\end{figure}

InCox has competitive performance compared with the offline fits for coefficient estimations, presenting dramatic improvement compared to Latest-batch-Lasso. Figure~\ref{fig:error} shows the coefficient estimation error (EE) in log scale across low, medium and high dimensional $p$, small and large streaming batch size and low and high censoring rate for two variants of InCox: our default InCox-W, with threshold $H = 80$ (blue curve), and InCox-NW, with $H = 0$ and no delayed update (yellow curve). Both curves overlap with that of Offline-S (black dashed curve), indicating that InCox performs as well as the stratified fit to all data received so far. With batches of 10, Offline-P (grey dashed curve) has a smaller error, because it compares subjects across batches (Remark~\ref{rem:price}). On the contrary, Latest-batch-Lasso shows much larger estimation errors than InCox across all settings, indicating its poor performance.

\begin{figure}[!t]%
\includegraphics[width=1\textwidth]{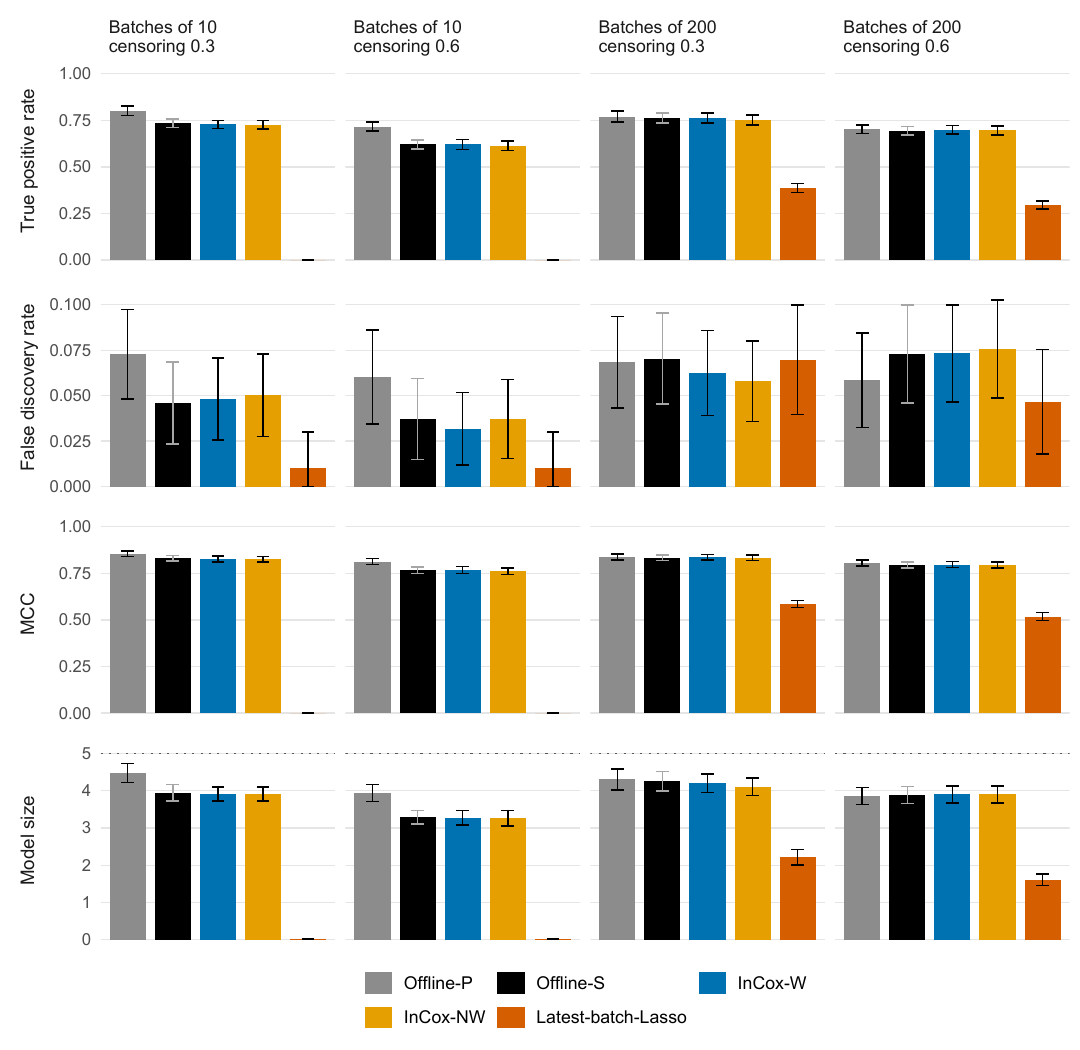}
\caption{Variable selection performance after the last batch with $p = 2000$. Each row represents one metric: true positive rate (true variables selected out of 5), false discovery rate, Matthews correlation coefficient (MCC) and model size (number of selected variables, the dotted line marks the 5 true variables). The false discovery rate and the MCC are taken as 0 when no variable is selected. Bars are means over 100 replicates with $\pm 2$ Monte Carlo standard errors. With batches of 10, Latest-batch-Lasso selected no variable in 99 of the 100 replicates.}\label{fig:selection}
\end{figure}

Figure~\ref{fig:selection} presents examinations of variable selection results for our high dimensional setting with $p=2000$ across all censoring rates and batch sizes. Similar conclusions are drawn as both InCox-W and InCox-NW achieve close to 0.75 MCC as offline methods, while the "New batch only" performs badly with small batch size and only achieves around 0.5 MCC for large batch size. For model size, we observe that InCox performs better for large batch size, low censoring rate compared to small batch size, high censoring rate, with the model size 3 to 4 out of 5 true signal variables. This is as expected because InCox also learns better when more data information is provided.  

\subsection{Prediction performance}
We additionally examine InCox's prediction performance on the test sample because this can also reflect the incremental model's performance on predicting future data with unknown outcomes. Our results show that InCox achieves the same concordance index as the offline stratified fit (Table~\ref{tab:cindex} last column) across all settings. An oracle result is also provided using the true coefficients to compute the linear predictors for risk stratification in the concordance calculation, and both InCox and offline methods show competitive performances even compared with the oracle result. This demonstrates the potential of using an updating incremental method for prediction on future data. 

\begin{table}[!t]
\caption{Concordance index on the test sample after the last batch.\label{tab:cindex}}%
\begin{tabular*}{\columnwidth}{@{\extracolsep\fill}lllll@{\extracolsep\fill}}
\toprule
$p$ & $m$ & Censoring & Oracle & Offline stratified/InCox \\
\midrule
20   & 10  & 0.3 & 0.746 & 0.744 \\
20   & 10  & 0.6 & 0.755 & 0.751 \\
20   & 200 & 0.3 & 0.744 & 0.743 \\
20   & 200 & 0.6 & 0.754 & 0.752 \\
\midrule
200  & 10  & 0.3 & 0.742 & 0.739 \\
200  & 10  & 0.6 & 0.755 & 0.749 \\
200  & 200 & 0.3 & 0.743 & 0.740 \\
200  & 200 & 0.6 & 0.752 & 0.748 \\
\midrule
2000 & 10  & 0.3 & 0.745 & 0.740 \\
2000 & 10  & 0.6 & 0.754 & 0.747 \\
2000 & 200 & 0.3 & 0.742 & 0.739 \\
2000 & 200 & 0.6 & 0.755 & 0.749 \\
\hline
\end{tabular*}
\begin{tablenotes}%
\item $p$, number of covariates; $m$, subjects per streamed batch; Censoring, censoring proportion. Oracle: concordance index of the true linear predictor $\mathbf{x}^\top\boldsymbol\beta_0$. Offline stratified/InCox: the offline stratified fit and InCox gave the same concordance index to three decimals in every setting.
\end{tablenotes}
\end{table}

\subsection{Computational cost}
\begin{figure}[!t]%
\includegraphics[width=1\textwidth]{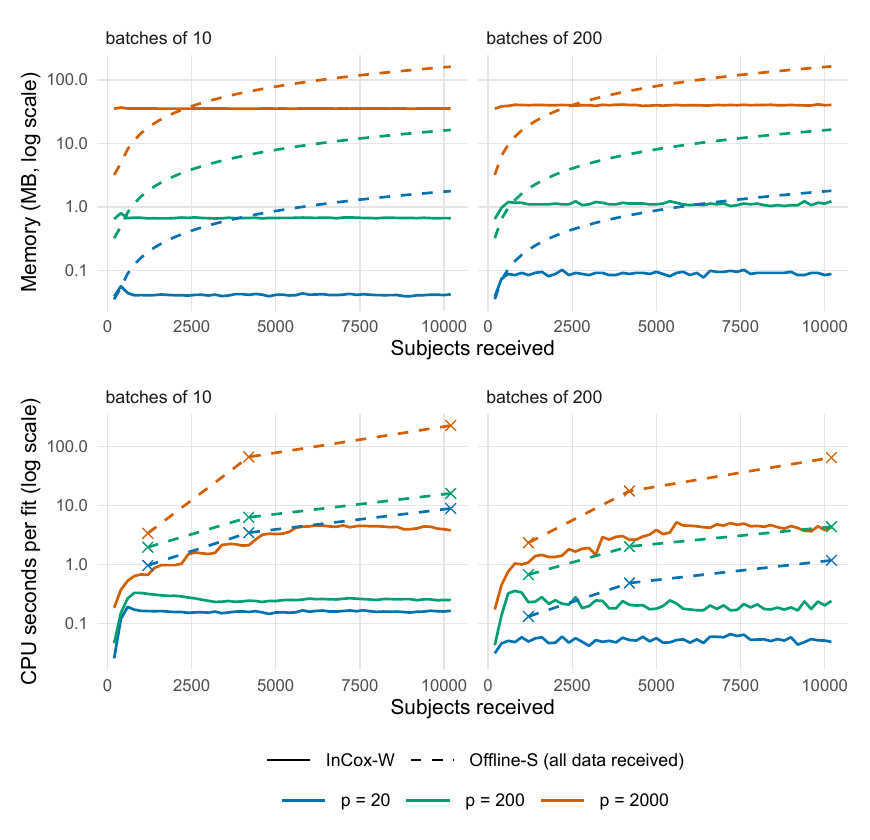}
\caption{Computational cost along a stream of 10,200 subjects in batches of 10 (left) and 200 (right) with censoring proportion 0.6. Top: memory held by InCox-W (summary and window, solid) and memory of all data received, which an offline fit needs (dashed). Bottom: CPU seconds of one update of InCox-W (solid, medians over bins of 200 subjects) and of one Offline-S fit to all data received (dashed, computed at 1200, 4200 and 10,200 subjects, crosses). The vertical scales are logarithmic.}\label{fig:cost}
\end{figure}

InCox has additional advantages of saving memory used and computational time. It does not require the storage of all data even if all data can be obtained as in our simulation study. From Figure~\ref{fig:cost} the first row, we can see that InCox curves (solid) are flat as the number of observations goes up, compared to an upward trend in the offline fit method (dashed), so InCox needs less memory once the stream holds more subjects than covariates. The benefit in computational time is also clear in the bottom left sub-figure: across all $p$ values with batch size 10, an InCox update takes less CPU time than an Offline-S fit to all data received up to that point. As expected, with batch size 200, fewer batches are streamed in, leading to a lower total CPU time. 

\subsection{Delayed update sensitivity}
\begin{figure}[!t]%
\includegraphics[width=1\textwidth]{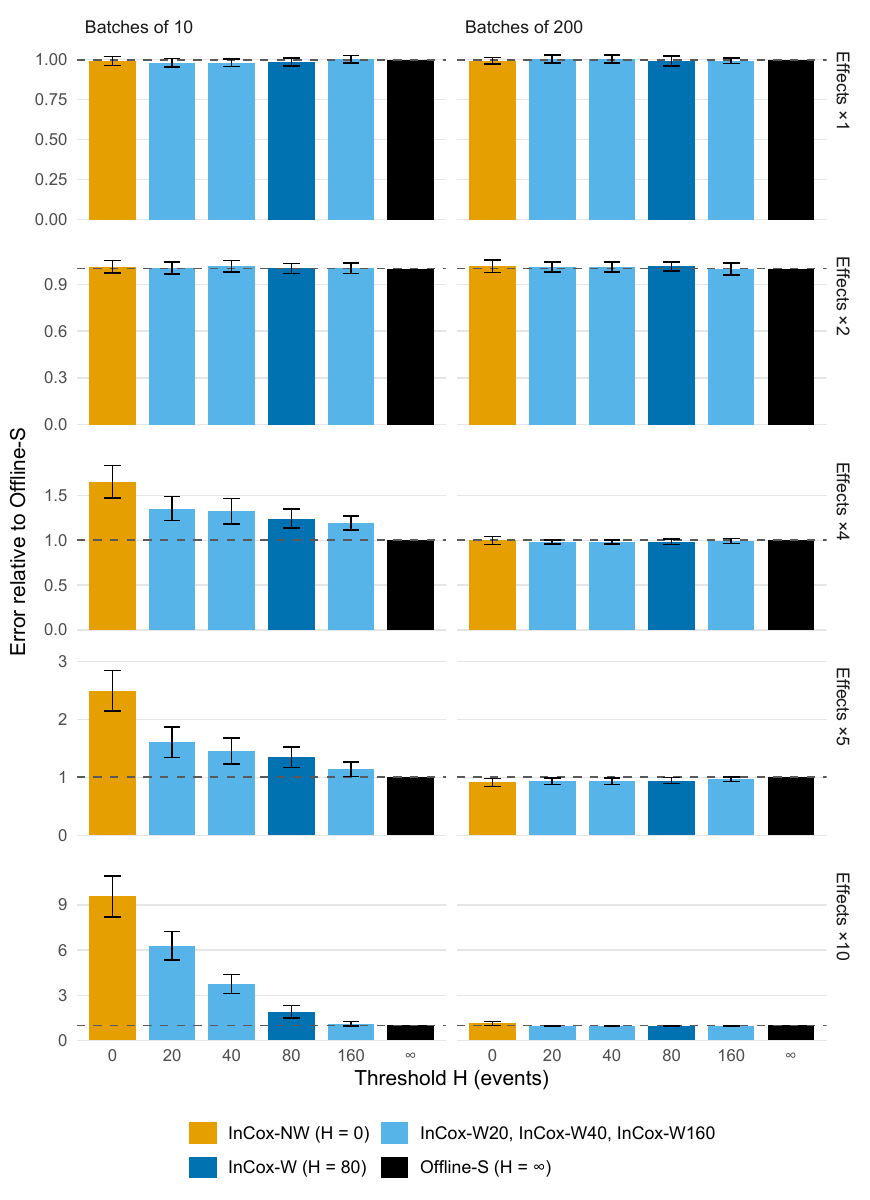}
\caption{Sensitivity to the event threshold $H$ with $p = 2000$ and censoring proportion 0.6. Y-axis values are ratios of the mean estimation error (EE) of InCox with threshold $H$ to that of Offline-S after the last batch, with $\pm 2$ delta-method standard errors. $H = 0$ is InCox-NW, $H = 80$ is InCox-W and $H = \infty$ is Offline-S (ratio 1, dashed line).}\label{fig:H-threshold}
\end{figure}

We examine the sensitivity of InCox to the user-defined event threshold $H$ by varying $H$ across small and large batch sizes and effect sizes measured by $\beta$'s. The relative error is the ratio of the mean EE of InCox to that of Offline-S after the last batch, so that Offline-S, which corresponds to $H = \infty$, has the value $1$. Figure~\ref{fig:H-threshold} shows that under the main simulation design (Effects $\times$ 1, $p=2000$, censoring rate 0.6) and a slightly larger effect (Effects $\times$ 2), there is no difference for different $H$ values. However, for larger effect sizes and a small batch size of 10, the larger the $H$ value, the smaller the relative error. This is only observed with the small batch size of 10, not the larger batch size of 200 (Figure~\ref{fig:H-threshold} right column). Results with different batch sizes and censoring rates are in Supplementary Material.

\subsection{Batch-specific baseline hazards}
\begin{figure}[!t]%
\includegraphics[width=1\textwidth]{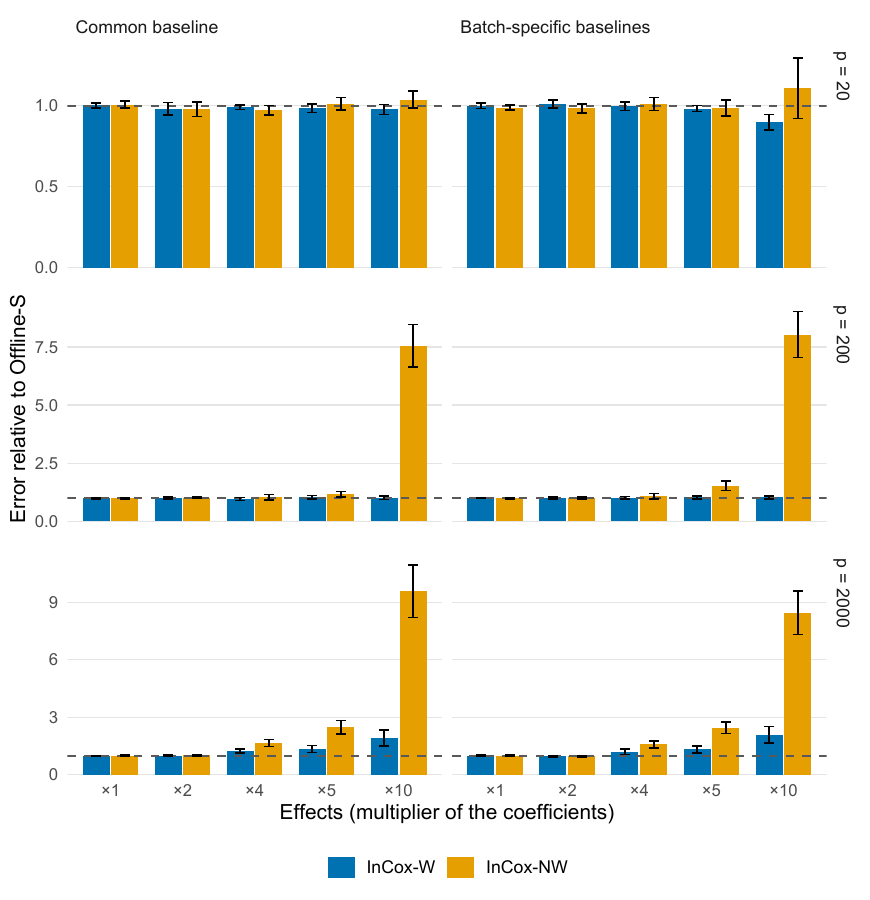}
\caption{Common and batch-specific baseline hazards with batches of 10 and censoring proportion 0.6. Y-axis values are ratios of the mean estimation error (EE) of InCox with threshold $H$ to that of Offline-S after the last batch, with $\pm 2$ delta-method standard errors. Dashed line: ratio 1.}\label{fig:baselines}
\end{figure}

We examine InCox when every batch, the first included, has its own baseline hazard. Figure~\ref{fig:baselines} reports two variants of InCox and their estimation errors relative to offline stratified fit across all $p$ and various $\beta$ scales with streaming batch size 10 and a high censoring rate 0.6. Comparing the left three bar plots to the right bar plots, we observe no obvious difference for InCox-W, representing that batch-specific baseline hazards do not change its error relative to Offline-S. This is expected, because each batch is its own stratum, so that the baseline hazards do not enter the stratified partial likelihood~\eqref{eq:batchnll}. Only InCox-NW at $p = 200$ and effects $\times 5$ differs clearly, with a relative error of $1.52$ under batch-specific baseline hazards and $1.16$ under a common baseline hazard. Similar results are found with different batch sizes and censoring rates (Supplementary Material). As for the different $\beta$ scales, InCox-NW shows much larger relative errors for larger $\beta$'s compared to InCox-W when $p = 200$ or $p = 2000$. This is consistent with our previous findings that larger effects require delayed update in InCox to achieve a decent performance.

\section{Application study}\label{sec:application}

\begin{figure}[!t]%
\includegraphics[width=1\textwidth]{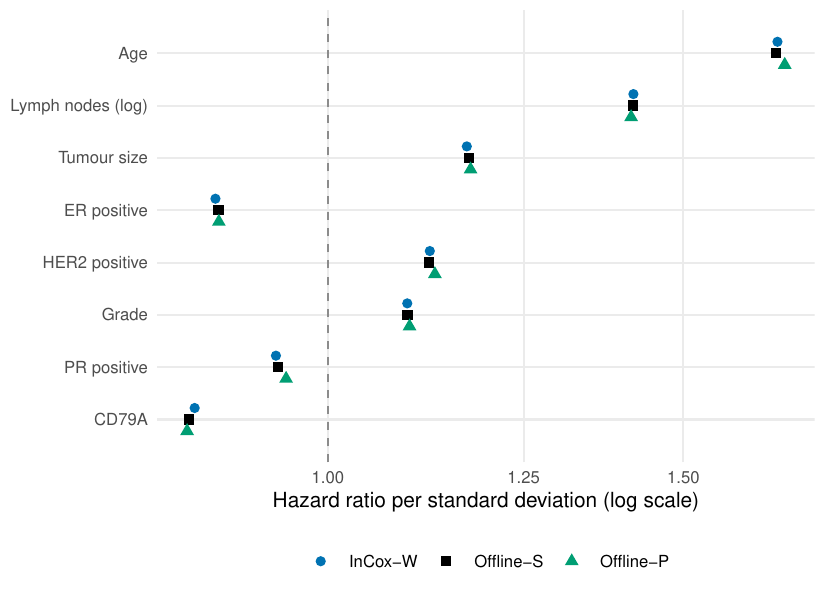}
\caption{Hazard ratios per standard deviation of the eight variables selected in the METABRIC data by InCox-W, Offline-S and Offline-P after the last cohort, on a logarithmic scale.}\label{fig:forest}
\end{figure}

We applied InCox to the METABRIC breast cancer data \citep{curtis2012genomic, pereira2016somatic}, as released on the cBioPortal data hub (study \texttt{brca\_metabric}). We kept the 1979 patients with gene expression data with the overall censoring rate 42.2\%. These patients came from five cohorts of 170 to 763 patients each, with censoring proportions from 30.7\% in cohort~3 to 56.5\% in cohort~1 (Table~\ref{tab:stream}). The covariates were seven clinical variables (age, the number of positive lymph nodes on the log scale, tumour size, grade, and oestrogen receptor (ER), HER2 and progesterone receptor (PR) status) and the 2000 genes with the largest variance in cohort~1 (treated as historical data), so that $p = 2007$. As an analyst would at the first update, we used cohort~1 alone to choose the genes, to impute missing values by medians and to standardise every covariate. Then cohorts were streamed in the order of their labels, each as one batch, so that InCox-W ($H = 80$) was fitted to cohort~1 and then updated four times. We compared its final estimate with Offline-S and Offline-P fitted to all 1979 patients, with the penalty of all three methods chosen by R-EBIC and the refit reported. The seven clinical variables carried the penalty weight 0.01 and every gene the weight 1, so that the clinical variables were penalised only lightly. The three methods selected the same eight variables: the seven clinical variables and one gene, \textit{CD79A} (Figure~\ref{fig:forest}). Older age (hazard ratio per standard deviation 1.67), more positive lymph nodes (1.42), larger tumours (1.17), HER2-positive tumours (1.12) and higher grade (1.09) were associated with a higher hazard of death, and ER-positive (0.88) and PR-positive (0.94) tumours and higher \textit{CD79A} expression (0.86) with a lower hazard, where the hazard ratios are those of InCox-W. The coefficients of InCox-W and Offline-S differed by at most 0.0062. 

Table~\ref{tab:stream} follows InCox-W along the stream and compares it after every cohort with Offline-S fitted to the cohorts received so far, the fit that would otherwise have to be recomputed from all stored records. Every cohort after the first held more than 80 deaths, so InCox-W absorbed each cohort into its summary after the fit at the next cohort: cohort~1 after the fit at cohort~2, cohort~2 after the fit at cohort~3 and cohort~3 after the fit at cohort~4. At the final fit, InCox-W therefore held the records of cohorts 4 and 5 only, 408 of the 1979 patients, and the other 1571 patients entered through the stored summary. After cohorts 1 and 2 nothing had yet been absorbed, so InCox-W and Offline-S coincided. After cohorts 3 to 5 their coefficients differed by at most 0.0062, and after every cohort the two methods selected exactly the same variables. The selected genes changed along the stream, from \textit{TMEM107} after cohort~1 to \textit{NKG7} and \textit{RBP7} after cohort~2, none after cohorts 3 and 4, and \textit{CD79A} after cohort~5. 

\begin{table}[!t]
\caption{InCox-W along the METABRIC cohort stream, compared after every cohort with Offline-S fitted to the cohorts received so far.\label{tab:stream}}%
\begin{tabular*}{\columnwidth}{@{\extracolsep\fill}lrrrrrrll@{\extracolsep\fill}}
\toprule
Cohort & $n_b$ & $d_b$ & Censoring (\%) & $N_b$ & $E_b$ & Raw & Genes selected & Max.\ difference \\
\midrule
1 & 520 & 226 & 56.5 & 520  & 226  & 520  & \textit{TMEM107}               & 0      \\
2 & 288 & 149 & 48.3 & 808  & 375  & 808  & \textit{NKG7}, \textit{RBP7}   & 0      \\
3 & 763 & 529 & 30.7 & 1571 & 904  & 1051 & none                           & 0.0058 \\
4 & 238 & 124 & 47.9 & 1809 & 1028 & 1001 & none                           & 0.0041 \\
5 & 170 & 115 & 32.4 & 1979 & 1143 & 408  & \textit{CD79A}                 & 0.0062 \\
\hline
\end{tabular*}
\begin{tablenotes}%
\item $n_b$, $d_b$ and Censoring: patients, deaths and censoring proportion of the cohort. $N_b$, $E_b$: patients and deaths received after the cohort. Raw: patients whose records InCox-W ($H = 80$) holds raw during the fit after the cohort; the other patients received enter through the stored summary, whereas Offline-S uses the records of all patients received. Genes selected: genes selected by both InCox-W and Offline-S, which selected the same variables, clinical variables included, after every cohort. Max.\ difference: largest absolute difference between the coefficients of InCox-W and Offline-S.
\end{tablenotes}
\end{table}

\section{Discussion}\label{sec:discussion}
InCox has several limitations. First, its stored summary holds the $p \times p$ matrix $\bJ$, so it saves memory only when the stream holds many more subjects than covariates; with $p = 2000$ and 1200 subjects, the summary alone needs more memory than all the raw records. Second, confining risk sets to batches allows a baseline hazard for every batch, but it loses information when the baseline hazard is in fact common, and the loss is largest for small batches (Remark~\ref{rem:price}). Third, our error bounds give sufficient conditions with constants far from sharp; they do not cover the penalties chosen by R-EBIC, and they cover the refit only on screening events whose probability is not bounded. Fourth, InCox does not handle delayed entry (left truncation). With it, continued follow-up of subjects in an absorbed batch could enter a later batch as a new record that starts where the earlier one ended, without counting these subjects twice. In a registry, follow-up continues after a batch has been absorbed, and adding updated records of absorbed patients to a later batch would count them twice. Fifth, the model assumes coefficients common to all batches, so under coefficient drift InCox targets a pseudo-true value rather than the current coefficients. Finally, InCox gives no online inference, which would need an approximate inverse of the stratified information that can be updated without the raw data.

The event threshold $H$ sets how many events the later batches must carry before a batch is absorbed, and so how long InCox keeps recent batches. With $H = 0$ (InCox-NW) every batch is absorbed after its own fit, and with $H = \infty$ InCox coincides with the offline stratified fit. Corollary~\ref{cor:delayed} shows that a larger $H$ delays the first absorption until more informative events have been received, which relaxes the condition that Theorem~\ref{thm:error} places on the first batch. How much this matters in practice depends on the size of the effects. With effects of clinical strength, the partial likelihood is close to quadratic over the range that the Lasso path explores, so a quadratic summary represents its batch well wherever it was built; in our main simulations, InCox-NW is almost as accurate as InCox-W.

With strong effects, the risk-set weights become very unequal, and the error of the quadratic summary grows exponentially with the change in the linear predictor from its expansion point (Supplementary Material). A summary built from few events can then misrepresent its batch, in line with the known failure of quadratic approximations to the likelihood for large coefficients, the Hauck--Donner effect \citep[Theorem~1 and Section~3.1]{yee2022hauck}. Our simulations show that this depends on the batch size as much as on the effect size (Figure~\ref{fig:H-threshold}). With batches of 200 subjects, every summary was built from many events, and every threshold, $H = 0$ included, matched the offline stratified fit, even with effects ten times those of our main settings. With batches of 10 subjects, the thresholds still agree for effects up to twice those of our main settings, but for larger effects the error of InCox-NW rises well above that of the offline stratified fit, and increasingly so as the effects grow. Holding recent batches reduces this excess error steadily as $H$ grows, and with $H = 160$ InCox is close to the offline stratified fit even with the largest effects studied.
We use $H = 80$ throughout; this value was fixed before the simulations reported here, and Figure~\ref{fig:H-threshold} shows the results for other thresholds. In practice, $H$ trades memory, and how long records are kept, against protection when effects are strong and updates carry few events, so batches with few events call for a larger $H$. Where governance rules require records to be discarded as soon as they have been processed, keeping recent batches needs the agreement of the data custodians; otherwise only InCox-NW, which keeps no batch beyond its own update, can be used. A data-driven choice of $H$ is left for future work.

Confining risk sets to batches is what one-pass processing allows, and it also makes InCox robust to baseline hazards that differ between batches, as they may when batches come from different hospitals, registries or periods. Batch-specific baseline hazards do not enter the stratified partial likelihood, so InCox and Offline-S remain correctly specified, whereas Offline-P, which compares subjects across batches under one baseline hazard, does not. The price of this robustness is efficiency when the baseline hazard is in fact common: each event is then compared only with the members of its own batch, and the information lost grows as the batches become smaller (Remark~\ref{rem:price}). The choice between the two therefore depends on how the batches are formed. When the batches are large, as are the cohorts of the METABRIC data, the price is small, and there Offline-S and Offline-P select the same variables with nearly the same coefficients. When the batches are small and come from a common source, merging consecutive batches into larger strata recovers part of the lost efficiency without returning to earlier records, provided that the strata are formed before their outcomes are seen and that the merged batches share a baseline hazard; we leave this extension for future work.

Our error bounds shrink with the number of informative events, not with the number of subjects, and R-EBIC also counts events rather than subjects. Under heavy censoring the information therefore grows slowly. This has two practical consequences. First, the size of the batches is better planned in terms of the events that they are expected to carry than in terms of patients: a batch with few events changes the fit little, and with strong effects its summary can misrepresent it. The batches must still be formed without their outcomes (Assumption~\ref{as:batches}), so a batch cannot be closed once a set number of deaths has been recorded; the delayed update offers a predictable alternative, because it waits for events before absorbing a batch rather than before forming it. Second, the threshold $H$ is itself a number of events, so the same $H$ keeps the patient-level data of more patients in a heavily censored stream than in a lightly censored one.

\section{Conclusion}\label{sec:conclusion}

We propose InCox, an incremental Lasso Cox model that updates its coefficient estimates from each new batch of survival data and a quadratic summary of earlier batches, without requiring access to earlier records. Risk sets are confined to batches, which is what one-pass processing allows and which permits a baseline hazard for every batch; the summary keeps its gradient term, so that the penalised update matches the earlier batches to first order; and a batch enters the summary only once the batches that follow it carry enough events. Our simulation results show that InCox provides estimates close to those of the offline fit (the fit to all data received so far) across both low- and high-dimensional settings and small and large batches. Our application study using the METABRIC data shows that it selects the same variables as the offline fit after every cohort becomes available. InCox has limitations. Its stored summary holds a $p \times p$ matrix, so it saves memory only when the stream holds many more subjects than covariates; our error bounds do not cover the penalties chosen by R-EBIC; outcomes are taken as final when their batch arrives; and InCox gives no online inference. Extensions to coefficient drift, to folded-concave penalties and to online inference are directions for future work.

\bibliographystyle{plainnat}
\bibliography{reference}
\end{document}